\documentclass[utf8]{FrontiersinHarvard} 
\usepackage[acronym]{glossaries}
\usepackage{url,hyperref,lineno,microtype,subcaption}
\usepackage[onehalfspacing]{setspace}
\usepackage{siunitx}
\usepackage{float}

\def\keyFont{\fontsize{8}{11}\helveticabold }
\def\firstAuthorLast{Sample {et~al.}} %use et al only if is more than 1 author
\def\Authors{Harald Handerkas\,$^{1,2,*}$, Tetyana Galatyuk\,$^{3,4,5}$, Yevhen Kozymka\,$^{4}$, Julia M\"ullner$^{1,2}$, Jerzy Pietraszko\,$^{3}$, Thomas Bergauer\,$^{2,\ddagger}$, Albert Hirtl\,$^{1,\ddagger}$ and Felix Ulrich-Pur\,$^{1,2,\ddagger}$}

\def\Address{$^{1}$TU Wien, Atominstitut, Vienna, Austria \\
$^{2}$Austrian Academy of Sciences, Marietta Blau Institute for Particle Physics, Vienna, Austria \\
$^{3}$ GSI Helmholtzzentrum für Schwerionenforschung GmbH, Darmstadt, Germany \\
$^{4}$ Technische Universität Darmstadt, Darmstadt, Germany \\
$^{5}$ Helmholtz Forschungsakademie Hessen für FAIR}

\def\corrAuthor{Harald Handerkas}
\def\corrEmail{harald.handerkas@tuwien.ac.at}

\makeglossaries
\newacronym{ict}{iCT}{ion computed tomography}
\newacronym{tof}{TOF}{time-of-flight}
\newacronym{lgad}{LGAD}{low-gain avalanche diode}
\newacronym{wet}{WET}{water equivalent thickness}
\newacronym{rsp}{RSP}{relative stopping power}
\newacronym{qcod}{QCOD}{quartile coefficient of dispersion}

\begin{document}
\onecolumn
\firstpage{1}

\title[Running Title]{Simulation-based evaluation of 4D track reconstruction performance for a prototype time-of-flight ion Computed Tomography setup using Corryvreckan} 

\author[\firstAuthorLast ]{\Authors} 
\address{}
\correspondance{}

\extraAuth{}

\maketitle
\text{Shared senior authorship} $\ddagger$ \\

\begin{abstract}
Ion computed tomography offers the potential to reduce range uncertainties in ion beam therapy by directly measuring the relative stopping power, thereby avoiding uncertainties associated with the conversion of Hounsfield units to relative stopping power in conventional X-ray-based imaging approaches. Within this work, a simulation framework based on OpenGATE was established for a prototype time-of-flight ion computed tomography setup. The framework incorporates single-particle track reconstruction capabilities using Corryvreckan, a reconstruction framework for test beam data. Simulations for particle rates ranging from \qty{1e6}{} to \qty{1e8}{\hertz} have been performed for the case without material present in the system as well as for \qty{5}{\centi\metre} thick phantoms consisting of water, bone and lung. From the time-of-flight of the reconstructed tracks, the corresponding water equivalent thickness of the simulated phantoms was evaluated. For particle rates up to \qty{5e7}{\hertz}, more than \qty{89}{\percent} of reconstructed tracks were shown to be correctly reconstructed from a single primary particle. At particle rates exceeding \qty{5e7}{\hertz}, the time window defining the set of potential hits for track reconstruction in Corryvreckan includes hits originating from multiple particles. This increases the likelihood of incorrect hit-to-track associations and thereby limits the tracking capabilities. For the accuracy of the measured water equivalent thickness from the reconstructed tracks, a relative error below \qty{0.6}{\percent} was achieved for all simulated cases.

\section{}
\tiny
 \keyFont{ \section{Keywords:} ion computed tomography, LGAD, ion therapy, time-of-flight, Corryvreckan, RSP accuracy}
\end{abstract}

\section{Introduction}

In ion beam therapy, a precise knowledge of the \gls{rsp} is needed for the treatment planning. Currently, treatment plans rely on X-ray based computed tomography images in combination with calibration curves. This procedure has an intrinsic error due to the conversion from Hounsfield units to \gls{rsp} \citep{schaffner_precision_1998}. In order to avoid this error emerging from the conversion, the aim of \gls{ict} is to measure the \gls{rsp} of ions within a patient directly. Within a collaboration between TU Wien, the Marietta Blau Institute for Particle Physics of the Austrian Academy of Sciences (MBI), the Helmholtzzentrum für Schwerionenforschung (GSI) and TU Darmstadt, Germany, a prototype \gls{ict} setup proposed in \cite{ulrich-pur_novel_2023} was constructed. First experiments have been conducted at the medical ion therapy and research center MedAustron \citep{benedikt2011medaustron} in Austria. The setup is based on \gls{tof} energy measurements as described in \cite{ulrich-pur_feasibility_2022}, which require single 4D particle tracking including spatial and timing information. The system consists of 12 single sided \gls{lgad} strip sensors \citep{kruger_lgad_2022} with a pitch of \qty{192}{\micro\metre}, orthogonally mounted in pairs grouped into six 4D tracking stations. The first two stations in front of the phantom are used for path estimation while the four stations in the back are used as \gls{tof} calorimeter as depicted in figure \ref{fig:fig1}. The readout of the sensors is done via the DOGMA readout system \citep{kozymka_cbm_2026} followed by applying sensor specific calibration and clustering within the go4 framework as described in \cite{kozymka_cbm_2026}. The preprocessed clustered data are then used for track reconstruction using the test beam data reconstruction framework Corryvreckan \citep{dannheim_corryvreckan_2021}.

The aim of this work is to study the rate capability of the current track reconstruction procedure using Corryvreckan featuring 4D tracking with simulated data. For this purpose, ideal single strip hits are obtained from simulation, excluding sensor calibration and clustering within the go4 framework. The performance goals are set by \cite{johnson_meeting_2024} with particle rates ranging from \qty{5e6}{\hertz} to \qty{5e7}{\hertz} with a \gls{rsp} resolution better than \qty{1}{\percent}.

\section{Method}

\subsection{Simulation}
For simulation, Gate 10.0.2 \citep{gate_software} was used with the physics list QGSP\_BERT\_EMZ \citep{geant4_qgsp_bert}. The geometry covers 12 detectors with the dimension \qty{8.6}{\milli\metre} x \qty{8.6}{\milli\metre} and a thickness of \qty{200}{\micro\metre} silicon (\textit{G4\_Si}) from the official GEANT4 material data base \citep{geant_4}. Figure \ref{fig:fig1} shows their positions, with the detectors within the 4D tracking layers separated by \qty{1.6}{\centi\metre} and the upstream and downstream detectors separated by \qty{20}{\centi\metre}. The \gls{tof} distance is \qty{90}{\centi\metre}. The phantom with a thickness of \qty{5}{cm} is placed between the fourth and fifth detector. Phantoms of the materials \textit{G4\_WATER} from the GEANT4 material data base as well as \textit{Lung} and \textit{Bones} from the OpenGATE material data base \citep{gate_software} were used. The \gls{tof} calorimeter consists of the \gls{lgad}s 5 to 12. Each simulation was performed with \qty{1e7}{} helium ions from a circular source with a diameter of \qty{1}{\centi\metre} to cover the full area of the sensor without simulating particles outside the sensitive area to optimize computing time. The energies chosen for the energy calibration were 63.3, 73.2, 97.2, 124.2, 177.8 and 205.2 MeV/u. This was motivated by the recently commissioned low-flux energies for helium ions, in analogy with the established low-flux settings for protons described in \cite{ulrich2021commissioning} at MedAustron. All other runs are simulated at 124.4 MeV/u. To mimic the measurement uncertainties of the \gls{lgad}s used in the \gls{tof}-\gls{ict} demonstrator \citep{kruger_lgad_2022}, an error drawn from a gaussian distribution with a standard deviation was applied to the measured position and time. For timing, a standard deviation of \qty{30}{\pico\second} and \qty{50}{\pico\second} was chosen to simulate best and worst case scenarios for the \gls{tof}-\gls{ict} setup. For the spatial resolution, a standard deviation $\sigma$ of \qty{55}{\micro\metre} was chosen to reproduce the performance of a strip sensor with binary readout ($\sigma = \frac{\text{pitch}}{\sqrt{12}}$) with a pitch of \qty{192}{\micro\metre}. To exclude particle interactions with low deposited energy, which would not result in a cluster after signal processing of the raw \gls{lgad} signals (see \cite{kozymka_cbm_2026}), interactions with deposited energies below \qty{50}{\kilo\electronvolt} are excluded.

% figure 1

\subsection{Data structure}
The output of the simulation procedure is adapted to the data structure of the DOGMA readout system used in experiments at MedAustron, which provides a timestamp leading and a timestamp trailing edge, time over threshold and spatial information. A limitation of the simulation is that no timestamp trailing edge and from that following no time over threshold is simulated. The spatial information is expressed as channel number on which a hit occurred. The data are structured in events with reference to a trigger signal and cover an adjustable time interval before and after the trigger followed by \qty{5}{\micro\second} dead time. In previous experiments at MedAustron, a pre-trigger window of \qty{3915}{\nano\second} and a post-trigger window of \qty{85}{\nano\second} were used with a trigger on detector 11, which was also taken into account in the simulated data. To integrate a time structure featuring a particle rate into the simulated data, a continuous timestamp was applied to each hit. This is achieved by assuming an equal distribution, which is created by adding a time offset, $\Delta t$, to each simulated event. The offset consists of a fixed amount depending on the EventID, plus a random number $r$ drawn from an equal distribution between 0 and 1, multiplied by the particle rate 

\begin{equation}
    \Delta t = (\text{EventID} + r) \times \frac{1}{\text{rate}}.
    \label{eq:time_offset}
\end{equation}

To create events, the simulated data with added time structure after equation \eqref{eq:time_offset} is grouped into trigger events according to the \qty{4}{\micro\second} trigger window. Thereby, also the dead time after each trigger is considered. The timing information of each hit is then redefined with respect to the time difference to the trigger in each event. Information available for the tracking for each individual hit includes TriggerID, indicating all entries belonging to the same trigger; Detector, describing the number of the strip \gls{lgad} that produced the hit; ChannNr, which indicates the spatial hit information in one dimension; and ToA, which relates to the time of arrival with respect to the trigger. For further analysis, EventID and ParentID are also available where the EventID labels all events resulting from a unique particle and its secondaries and ParentID, describing if a hit occurred from a primary particle (ParentID = 0) or from secondaries (ParentID $>$ 0). As this information cannot be observed in a real experiment, it is not used for tracking for the simulated data.

\subsection{Tracking}
The track reconstruction is done using the test beam data reconstruction framework Corryvreckan \citep{dannheim_corryvreckan_2021} originally developed for pixel detectors. Corryvreckan was chosen since it is modular-based, thus allowing to implement custom written modules. It features track-based alignment, making correcting translations and rotations of the sensor positions in the real setup possible. Its standard workflow consists of an EventLoader module for loading data into the framework. This is followed by clustering, which groups individual hits that are close in space or time into clusters, depending on the chosen module. These are then used by the following tracking module for the track reconstruction. 

To use the default tracking modules provided, the hits from the strip detectors are converted to virtual pixel for each 4D tracking layer by matching them in pairs via a minimum time difference between $x$ and $y$ hits before loading them into the reconstruction framework via a custom written EventLoader module

\begin{equation}
    \begin{bmatrix} x \\ y \end{bmatrix} = \begin{bmatrix} \text{LGAD}_x \\  \text{LGAD}_y(\Delta t_{\text{min}})  \end{bmatrix}.
    \label{eq:pair_matching}
\end{equation}

For a successfully reconstructed pair of a primary particle, the EventID must be equal for both entries and the ParentID must be 0 to indicate a primary particle. To exclude nonphysical pairs, a maximum time difference for $\Delta t$ is chosen at \qty{1}{\nano\second}. A clustering module is used in Corryvreckan, although the simulated data is already clustered and in real experiments, clustering is performed during pre-processing before the data is loaded into Corryvreckan. The \textit{Clustering4D} module is required for the workflow to convert the loaded hits into cluster objects. To eliminate the impact of repeated clustering, the cluster matching cut is set to \qty{0}{\nano\second}, meaning that each hit is counted as a separate cluster. Tracking is performed using the \textit{Tracking4D} module for runs without a phantom, and the \textit{TrackingMultiplet} module for runs with a phantom. The latter uses a separate fit for the upstream (\gls{lgad} 1–4) and downstream (\gls{lgad} 5–12) detectors, compensating for scattering induced by the phantom. In both cases, the tracks are reconstructed using a general broken line fit \citep{kleinwort2012general} which requires a hit on all sensor planes. The tracking algorithm defines potential hits that contribute to the track by including all data within a set time window, which is defined by a time cut, as well as a spatial cut that defines the maximum distance between the reconstructed track and the measured hit on each detector. For the simulated data, the time cut was set to \qty{15}{\nano\second}, motivated by measured times at MedAustron between the first and last \gls{lgad}, and the spatial cut was chosen at \qty{8.6}{\milli\metre} so that the whole active area of the sensors was included. This is necessary due to displacements caused by scattering during the \gls{tof} calorimeter, which can be in the order of mm between \gls{lgad} 5 and \gls{lgad} 12. The parameter \textit{unique\_cluster\_usage} was set to ensure each hit was only used once. The data of the reconstructed tracks are written to a ROOT \citep{root} file containing spatial and timing information as well as EventID and ParentID for each track intersection with a detector with another custom written module. A reconstructed track is only considered reconstructed correctly if it contains only hits from the same primary particle. This was done by checking if the EventIDs of all entries are identical and all ParentIDs are 0. The quotient between all successfully reconstructed tracks from a single primary particle $\text{T}_{\text{primary}}$ and the number of total reconstructed tracks $n$ is referred to as track purity ($\text{TP}$) in this work

\begin{equation}
    \text{TP} = \frac{\text{T}_{\text{primary}}}{n}.
\end{equation}

\subsection{Energy and WET calibration}

In ion beam therapy, the radiological thickness is commonly expressed in \gls{wet} \citep{zhang2009calculation} which relates a material of thickness $l_\text{m}$ to water with a chosen thickness so that the energy loss within the materials is equal. The \gls{wet} can be defined as

\begin{equation}
    l_{\text{w}} = l_{\text{m}} \frac{\rho_{\text{m}}}{\rho_{\text{w}}} \frac{S_{\text{m}}}{S_{\text{w}}},
    \label{eq:wet_definition}
\end{equation}

where $\rho_\text{m}$ and $\rho_\text{w}$ denote the mass densities of the materials, respectively, $S_\text{m}$ and $S_\text{w}$ the corresponding mean stopping powers and $l_{w}$ the phantom thickness expressed in \gls{wet}. Motivated by the use of homogeneous phantoms, a linear relationship between the \gls{wet} and \gls{rsp} is assumed in this work

\begin{equation}
    \text{WET} = \int_0^{l_\text{m}}{\text{RSP} \cdot dx} \approx \text{RSP} \cdot l_{\text{m}}.
    \label{eq:wet_approx}
\end{equation}

\subsubsection{Reference RSP}
The ground truth for the \gls{rsp} of \textit{G4\_WATER} is by definition 1. For the materials \textit{Bones} and \textit{Lung}, the ground truth was evaluated by simulation following the used approach in \cite{ulrich-pur_feasibility_2022} where the materials were placed in front of a water box which was used to measure the range by extracting the $\text{R}_{80}$. The $\text{R}_{80}$ is the depth in water at which the dose falls to \qty{80}{\percent} of its maximum value on the distal side of the Bragg peak \citep{gnacadja2022optimization}. For each material, the thicknesses was varied from \qty{0.5}{\centi\metre} to \qty{5}{\centi\metre} in steps of \qty{0.5}{\centi\metre}. The measured range differences allows to calculate the \gls{wet} for different phantom thicknesses. With the information of the \gls{wet} and phantom thickness, the \gls{rsp} is calculated via the slope of a linear fit according to equation \eqref{eq:wet_approx}.

\subsubsection{Energy calibration}
In order to convert the measured \gls{tof} to the corresponding kinetic energy of the ion, the median of the \gls{tof} distribution was fitted to the median of the kinetic energy from simulation upstream of \gls{lgad} 5, which is the first detector of the \gls{tof} calorimeter. In analogy to the experimental workflow in real experiments, a fifth order polynomial
\begin{equation}
    E_{\text{TOF}} = \sum_{i=0}^{5} c_{i}\cdot \text{TOF}^{i}
    \label{eq:energy_calibration}
\end{equation}
was used with the coefficients $c_{i}$ fitted from 7 energies ranging from 63.3 to 205.2 MeV/u.

\subsubsection{WET calibration}
In order to convert the measured energy from equation \eqref{eq:energy_calibration} to a \gls{wet}, $E_{\text{TOF}}$ and the input energy $E_{\text{in}}$ in front of the phantom need to be converted to a range in water using a simulated fifth order range polynomial $\text{P}_{\text{range}}(E)$. $\text{P}_{\text{range}}(E)$ was fitted by using the simulated $\text{R}_{80}$ inside a \textit{G4\_WATER} phantom with helium ions at energies ranging from 0 to 300 MeV/u in steps of 5 MeV/u. The resulting range difference between the measured $E_{\text{TOF}}$ and calibrated input energy is the measured \gls{wet}

\begin{equation}
    \text{WET} = \text{P}_{\text{range}}(E_{\text{in}}) - \text{P}_{\text{range}}(E_{\text{TOF}}).
    \label{eq:wet_experiment}
\end{equation}

The actual value of $E_{\text{in}}$ consists of the energy delivered by the accelerator $E_{\text{beam}}$ reduced by a correction term $\Delta E$ caused by energy loss due to the \gls{lgad} layers 1 to 4 and air between the layers

\begin{equation}
    E_{\text{in}} = E_{\text{beam}} - \Delta E.
    \label{eq:energy_correction}
\end{equation}

$\Delta E$ was chosen so that for a reference run without phantom, the measured \gls{wet} resulted in \qty{0}{\milli\metre}.

\subsubsection{Quantification}
To quantify the resulting distributions after the calibration procedure for all reconstructed tracks, the precision of the energy and \gls{wet} is evaluated with the \gls{qcod}
\begin{equation}
    \text{QCOD} = \frac{\text{Q}_3 - \text{Q}_1}{\text{Q}_1 + \text{Q}_3},
\end{equation}

with $\text{Q}_1$ and $\text{Q}_3$ being the first and third quartiles of the distribution. The accuracy for the \gls{wet} is evaluated with the absolute relative error $\epsilon$ 
\begin{equation}
    \epsilon = \frac{|\text{WET}_{\text{ref}} - \text{WET}_{\text{meas}}|}{\text{WET}_{\text{ref}}},
    \label{eq:wet_accuracy}
\end{equation}

with $\text{WET}_{\text{meas}}$ being the measured value and $\text{WET}_{\text{ref}}$ being the ground truth. The accuracy of the reconstructed energy is evaluated analog to equation \eqref{eq:wet_accuracy} with the extracted energy upstream of \gls{lgad} 5 from simulation being the reference value.

\section{Results}

\subsection{Without phantom}
Without a phantom in the system, the amount of incorrect matches between orthogonal strip hits within the 4D tracking stations to virtual pixels, according to equation \eqref{eq:pair_matching} indicated by differing EventIDs or ParentIDs, could be verified to be below \qty{0.02}{\percent} for rates up to \qty{1e8}{\hertz} with ideal detector time resolution, \qty{30}{\pico\second} and \qty{50}{\pico\second}. The track purity after reconstruction remains close to \qty{100}{\percent} for rates up to \qty{1e7}{\hertz} and reduces to about \qty{84}{\percent} up to rates of \qty{1e8}{\hertz}. At \qty{5e7}{\hertz}, a purity of about \qty{95}{\percent} was achieved (figure \ref{fig:Subfigure2.1}). The performance of the ideal detector time resolution case is slightly better compared to the realistic scenarios (\qty{30}{}, \qty{50}{\pico\second}). For all cases, the impact of secondaries on the track purity indicated by at least one hit within a reconstructed track with a ParentID $\neq 0$ is below \qty{0.03}{\percent} as shown in figure \ref{fig:Subfigure2.2}. The impact due to a mismatch of the EventID of at least one hit within a track is in the order of \qty{16}{\percent} (figure \ref{fig:Subfigure2.3}) for rates at \qty{1e8}{\hertz}. For the wrongly reconstructed cases, most tracks have 8 hits with identical EventID (figure \ref{fig:Subfigure2.4}). The number of reconstructed tracks increased from \qty{2.4e6}{} at \qty{1e6}{\hertz} to \qty{2.8e6}{} at \qty{1e8}{\hertz}.

% figure 2

The precision of the \gls{tof} measurement is constant up to a rate of \qty{1e7}{\hertz} with a \gls{qcod} of \qty{0.02}{\percent}, \qty{0.22}{\percent} and \qty{0.37}{\percent} for the cases ideal, \qty{30}{\pico\second} and \qty{50}{\pico\second}, respectively (figure \ref{fig:Subfigure3.1}). For the measured energy, all rates and detector time resolutions show a rate independent \gls{qcod} up to \qty{1e7}{\hertz} of \qty{0.05}{\percent} for ideal time resolution, \qty{0.53}{\percent} for \qty{30}{\pico\second} and \qty{0.88}{\percent} for \qty{50}{\pico\second} (figure \ref{fig:Subfigure3.2}). The distribution for the \gls{wet} is centered around 0 containing negative values (figure \ref{fig:Subfigure3.3}) which prevented a physically meaningful calculation of the \gls{qcod} for this case.

% figure 3

\subsection{Phantom}
For the cases with \qty{5}{\centi\metre} thick phantoms of the materials \textit{G4\_WATER}, \textit{Bones} and \textit{Lung}, the incorrectly matched pairs between orthogonal strip hits within the 4D tracking stations to virtual pixels could be verified to be below \qty{0.02}{\percent} as in the case without phantom. The track purity remains around \qty{100}{\percent} up to a rate of \qty{1e7}{\hertz} and reduces to \qty{89}{\percent} for \textit{Lung} and \qty{91}{\percent} for \textit{Bones} and \textit{G4\_WATER} at \qty{5e7}{\hertz}. At \qty{1e8}{\hertz}, the purity drops to \qty{67}{\percent} for \textit{Lung} and to about \qty{73}{\percent} for \textit{Bones} and \textit{G4\_WATER} (figure \ref{fig:Subfigure4.1}). The lowest value (\qty{68}{\percent}) is observed for \textit{Lung} at a detector time resolution of \qty{50}{\pico\second}. The reduction of the track purity emerges mainly from wrongly reconstructed EventIDs (figure \ref{fig:Subfigure4.2}). The impact of secondaries on the track purity is below \qty{0.5}{\percent} for the worst performing case of \textit{Bones} at \qty{1e8}{\hertz}. The number of reconstructed tracks is \qty{4.2e5}{} for \textit{G4\_WATER}, \qty{2.4e5}{} for \textit{Bones} and \qty{1.2e6}{} for \textit{Lung}. The precision of the \gls{wet} reduces with inferior time resolution with minor rate dependency at rates above \qty{5e7}{\hertz}. The \gls{qcod} ranges for rates of \qty{1e6}{\hertz} for \textit{G4\_WATER} from \qty{0.7}{\percent} to \qty{1.7}{\percent}, for \textit{Bones} from \qty{0.6}{\percent} to \qty{1.0}{\percent} and for \textit{Lung} from \qty{1.7}{\percent} to \qty{11.5}{\percent} (figure \ref{fig:Subfigure4.3}). The accuracy of the \gls{wet} is independent of the particle rate for all cases except for lung under realistic settings at rates of \qty{1e8}{\hertz} (figure \ref{fig:Subfigure4.4}). The relative error ranges for \textit{G4\_WATER} from \qty{0.59}{\percent} to \qty{0.61}{\percent}, for \textit{Bones} from  \qty{0.32}{\percent} to \qty{0.34}{\percent} and for \textit{Lung} from \qty{0.07}{\percent} to \qty{0.10}{\percent}.

% figure 4

\section{Discussion}

\subsection{Tracking}
For all simulated cases, a correct matching between orthogonal strip sensors to virtual pixel hits could be shown for \qty{99.98}{\percent} of the input data for Corryvreckan by comparing EventIDs and ParentIDs of the individual pairs. The impact of secondaries on the track purity, evaluated by extracting reconstructed tracks with a ParentID differing from 0, could be shown to be under \qty{0.03}{\percent} for runs without a phantom as summarized in figure \ref{fig:Subfigure2.2} and below \qty{0.5}{\percent} for runs with a \qty{5}{\centi\metre} thick phantom of the material \textit{Bones}. The total track purity reduces at rates of \qty{5e7}{\hertz} for the cases without a phantom (figure \ref{fig:Subfigure2.1}) as well as for the cases with phantoms (figure \ref{fig:Subfigure4.1}). At \qty{5e7}{\hertz} the average time difference between each simulated particle is \qty{20}{\nano\second} following from equation \eqref{eq:time_offset}. This time difference is in the order of the chosen time cut for tracking of \qty{15}{\nano\second}, which sets the maximum allowed time between hits within one reconstructed track. If a primary particle is lost due to a nuclear interaction or scattering, hits from other particles within the same time window may be incorrectly combined with the remaining hits. This can lead to the reconstruction of erroneous tracks consisting of hits from multiple particles. With a phantom present in the system, scattering increases due to the increased material in the system and increased energy loss of the ions leading to lower track purity compared to runs without a phantom present in the system. At a rate of \qty{5e7}{\hertz}, the best result for the track purity was observed for runs with \textit{Bones} with \qty{90.7}{\percent} followed by runs with \textit{G4\_WATER} with \qty{90.5}{\percent} and \textit{Lung} with \qty{89.4}{\percent}. A clear explanation why the \textit{Bones} phantom leads to a higher track purity compared to the less dense \textit{Lung} phantom could not be found within this work, however it was observed that the number of reconstructed tracks for \textit{Lung} is higher with \qty{1.2e6}{} tracks compared to the runs with \textit{Bones} phantoms with only \qty{2.4e5}{} tracks leading to a higher rate in the \gls{tof} calorimeter for runs with less dense materials. From this discussion follows that the main issue which reduces the track purity and therefore the tracking performance, is having multiple primary particles in the system within the time cut of \qty{15}{\nano\second} chosen for the tracking. By introducing further smaller time cuts between detector layers, the rate capabilities of the track reconstruction workflow could be improved by reducing the impact of this issue. 

\subsection{Energy and WET evaluation}
The accuracy of the energy as well as the \gls{wet} calibration procedure without phantom could be shown to be rate independent up to a particle rate of \qty{1e8}{\hertz} as depicted in figure \ref{fig:3}. The results for the measured \gls{wet} shown in figure \ref{fig:Subfigure3.3} are centered around 0 following from the chosen value for $\Delta E$ according to equation \eqref{eq:energy_correction}. The precision of the \gls{tof}, energy as well as the \gls{wet} measurements decreases with inferior time resolution of the detectors as expected from \cite{krah_comprehensive_2018} expressed by the inferior \gls{qcod} and the plotted quartiles in figure \ref{fig:3} but does not depend on the particle rate.

For the cases with phantoms, the dependency of the precision of the \gls{wet} is indicated in figure \ref{fig:Subfigure4.3} by the \gls{qcod}. The cases with ideal detector time resolution perform the best followed by \qty{30}{\pico\second} and \qty{50}{\pico\second}. No rate dependency is observed up to a particle rate of \qty{5e7}{\hertz}. The \gls{qcod} is not translation invariant leading to a value closer to 0 if shifted to higher values, resulting in runs with a phantom of the material \textit{Bones} having the lowest \gls{qcod} followed by \textit{G4\_WATER} and \textit{Lung}. The time resolution has a minor effect on the \gls{wet} accuracy which is always below \qty{0.03}{\percent} as depicted in figure \ref{fig:Subfigure4.4} when comparing the cases of ideal time resolution with the cases \qty{50}{\pico\second}. However, no visible trend for the impact on the relative error of the \gls{wet} could be observed since the cases with ideal time resolution performs slightly worse for \textit{G4\_WATER} and \textit{Bones} while it performs best for \textit{Lung}. An accuracy of \qty{0.61}{\percent} for the measured \gls{wet} could be demonstrated for the worst performing simulated case of \textit{G4\_WATER} at \qty{50}{\pico\second}, fulfilling the performance goals set in \cite{johnson_meeting_2024}.

A potential cause for the observed relative errors for the \gls{wet} in figure \ref{fig:Subfigure4.4} is the calibration curve for the energy which was interpolated between seven energy points. The number of available points is restricted by available commissioned energies usable for experiments at MedAustron, as well as by restricted measurement time. Another possible reason for the inaccuracy are systematics which are not yet fully understood and considered in the calibration procedure. Currently, $E_{\text{in}}$ is chosen based on a reference measurement without phantom which considers the full space between \gls{lgad} 4 and \gls{lgad} 5 filled with air. The placement of a phantom reduces the space filled with air which can lead to deviations from the calibration. Since the focus of this work was set on demonstrating the rate capabilities of the current analysis and calibration framework, the improvement of the calibration procedure including these cases is not further studied in this work.

\subsection{Limitations}
Within this work, a simulation framework for a prototype \gls{ict} setup used at MedAustron was created together with an implementation of a tracking procedure with the test beam data reconstruction framework Corryvreckan. With the simulated data, rate capabilities for the tracking and calibration procedure could be verified up to a particle rate of \qty{5e7}{\hertz}. As limiting factor for the track purity, the global time cut of \qty{15}{\nano\second} could be identified. For higher particle rates, further time cuts between detector layers would need to be introduced in the tracking procedure.

Regarding the simulated beam, a constant rate was assumed. For more realistic scenarios, the actual spill and micro spill structure of the facility would need to be implemented. Furthermore, the presented workflow does not include a simulation of the signal response of the sensors. Since an upgrade to trench isolated \gls{lgad}s \citep{bisht2023characterization} with improved fill factor is currently in progress, the fill factor of \qty{94}{\percent} \citep{kruger_lgad_2022} of the currently used \gls{lgad}s is not considered within the simulation.

\section*{Conflict of Interest Statement}
 The authors declare that the research was conducted in the absence of any commercial or financial relationships that could be construed as a potential conflict of interest.

\section*{Author Contributions}
HH: Writing – original draft, Visualization, Conceptualization, Software, Formal analysis
TG: Supervision, Writing – review \& editing
YK: Writing – review \& editing
JM: Conceptualization, Writing – review \& editing
JP: Supervision, Writing – review \& editing
TB: Supervision, Resources, Project administration, Writing – review \& editing
AH: Supervision, Funding acquisition, Resources, Project administration, Writing – review \& editing
FU: Supervision, Conceptualization, Funding acquisition, Software, Writing – review \& editing, Project administration

\section*{Funding}
This research was funded in part by the Austrian Science Fund (FWF) Erwin-Schrödinger Grant Nr. J 4762-N, GSI-TU Darmstadt F\&E, DFG GRK 2128, DFG IGRK 2891 and the European Union’s Horizon 2020 research and innovation programme under grant agreement no 824093 (STRONG2020), 871072 and FAIR Phase-0. The financial support of the Austrian Ministry of Education, Science, and Research is gratefully acknowledged for providing beam time and research infrastructure at MedAustron.

\setglossarystyle{long}
\renewenvironment{theglossary}
  {\begin{longtable}{@{}p{0.12\textwidth}p{0.68\textwidth}p{0.15\textwidth}@{}}}
  {\end{longtable}}
\printglossary[type=\acronymtype]

\section*{Acknowledgements}
The authors acknowledge TU Wien Bibliothek for financial support through its Open Access Funding Programme.

\section*{Data Availability Statement}
Raw data leading to the presented results are available upon reasonable request from the corresponding author.

\bibliographystyle{Frontiers-Harvard} 

\bibliography{bibliography}

\newpage

\section*{Figure captions}

\setcounter{figure}{0} 
\begin{figure}[H]
    \centering
    \includegraphics[width=\linewidth]{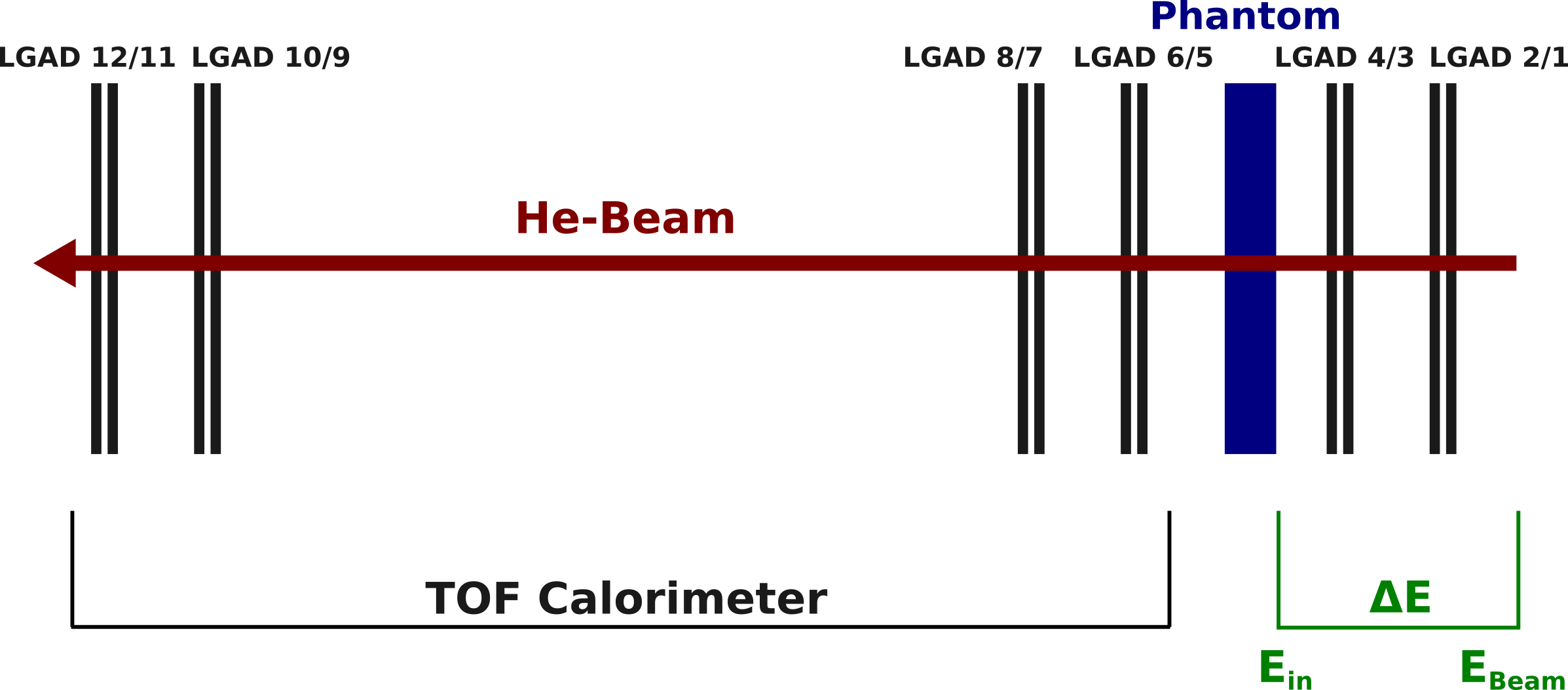}
    \caption{Schematic of the iCT setup including TOF Calorimeter and energies $E_{\text{beam}}$, $E_{\text{in}}$ and $\Delta E$ used for the WET calibration defined in equation \eqref{eq:energy_correction}. The 12 LGADs are positioned at 0, 1.6, 10, 11.6, 30, 31.6, 40, 41.6, 120, 121.6, 130 and \qty{131.6}{\centi\metre}.}
    \label{fig:fig1}
\end{figure}

\setcounter{figure}{2}
\setcounter{subfigure}{0}
\begin{subfigure}[H]
\setcounter{figure}{2}
\setcounter{subfigure}{0}
    \centering
    \begin{minipage}[t]{0.48\textwidth}
        \includegraphics[width=\linewidth]{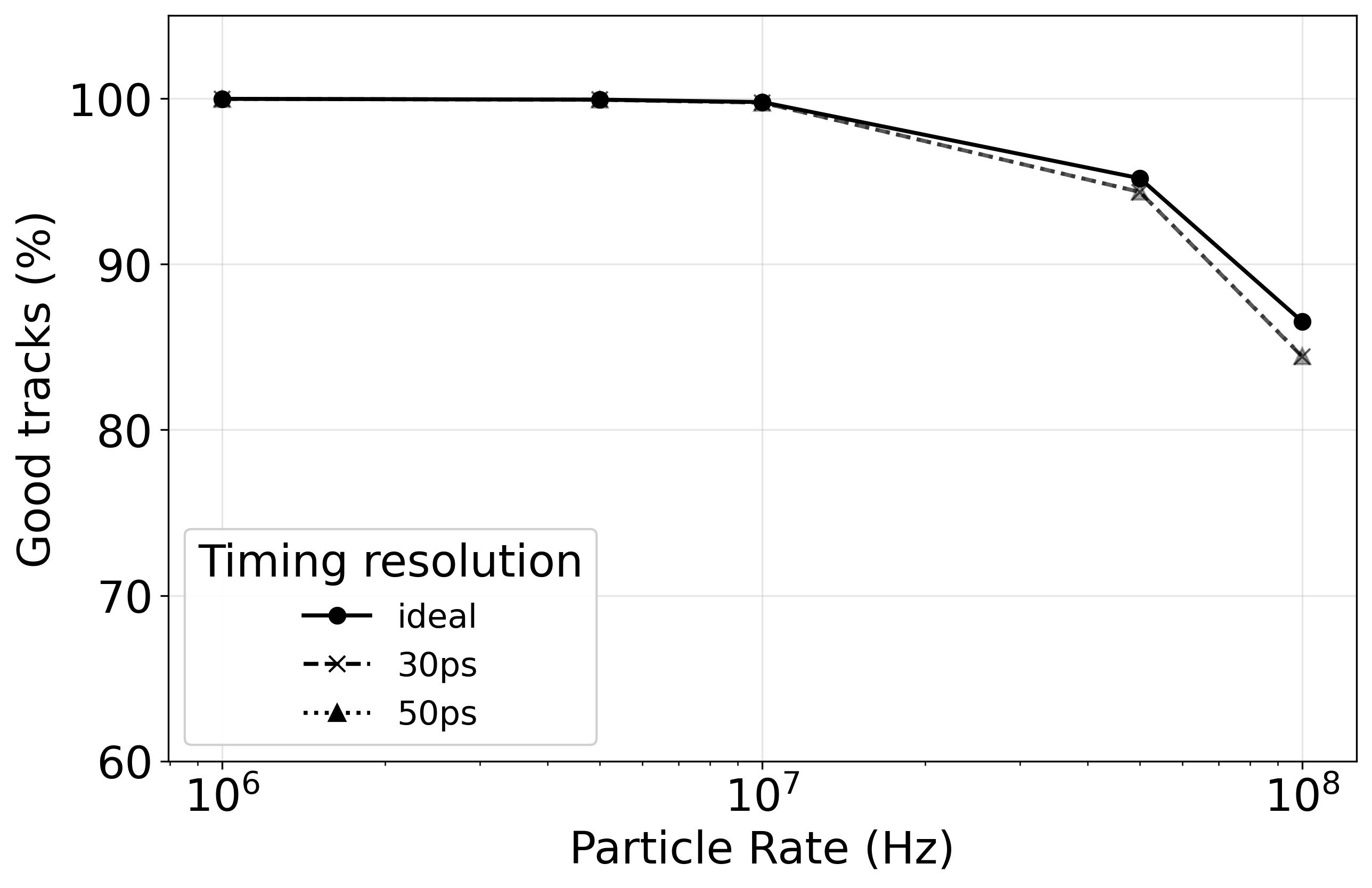}
        \caption{Track purity.}
        \label{fig:Subfigure2.1}
    \end{minipage}  
\hfill
\setcounter{figure}{2}
\setcounter{subfigure}{1}
    \begin{minipage}[t]{0.48\textwidth}
        \includegraphics[width=\linewidth]{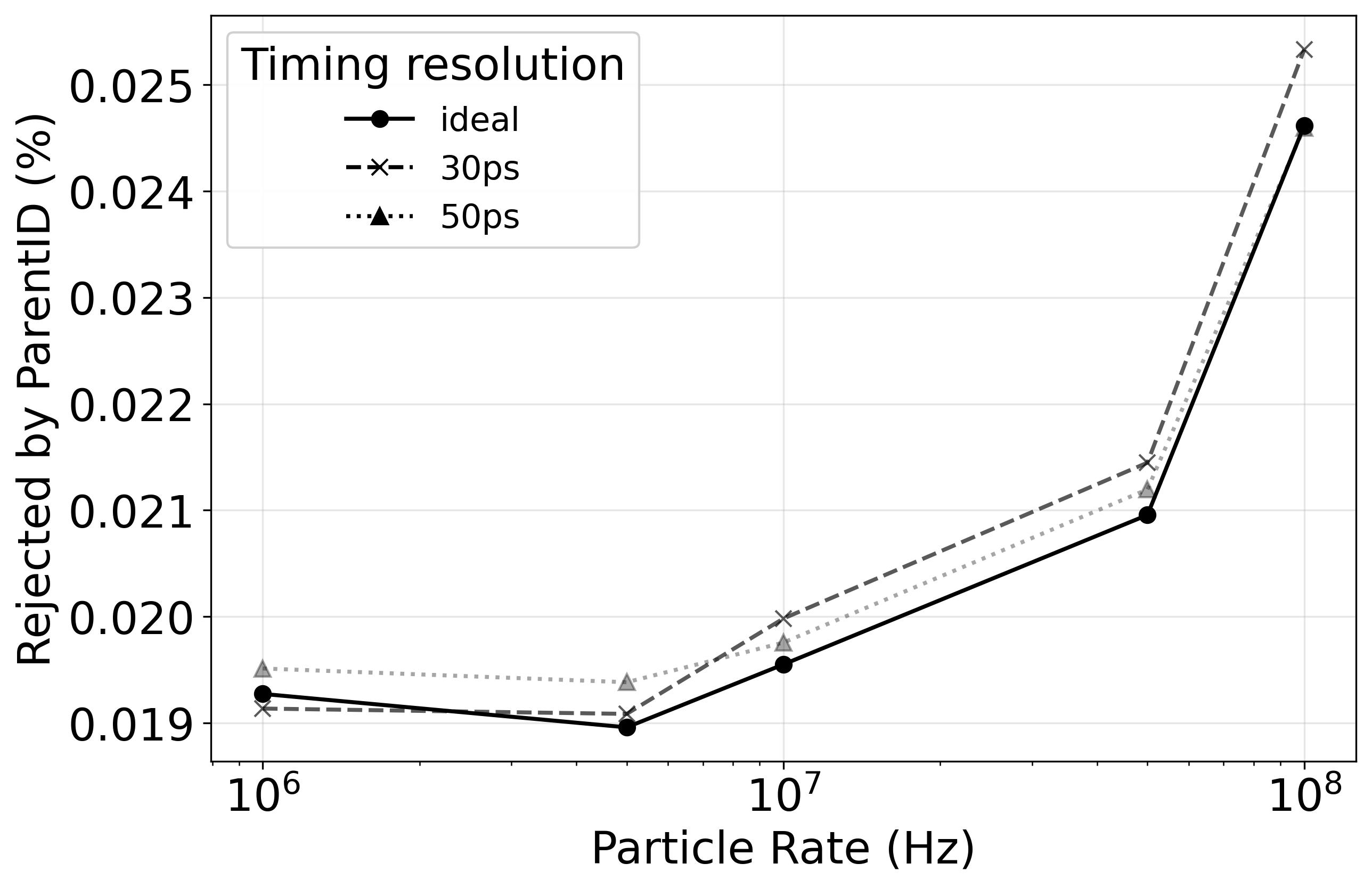}
        \caption{Mismatch due to different ParentID.}
        \label{fig:Subfigure2.2}
    \end{minipage}
\vspace{0.5cm}
\setcounter{figure}{2}
\setcounter{subfigure}{2}
    \centering
    \begin{minipage}[t]{0.48\textwidth}
        \includegraphics[width=\linewidth]{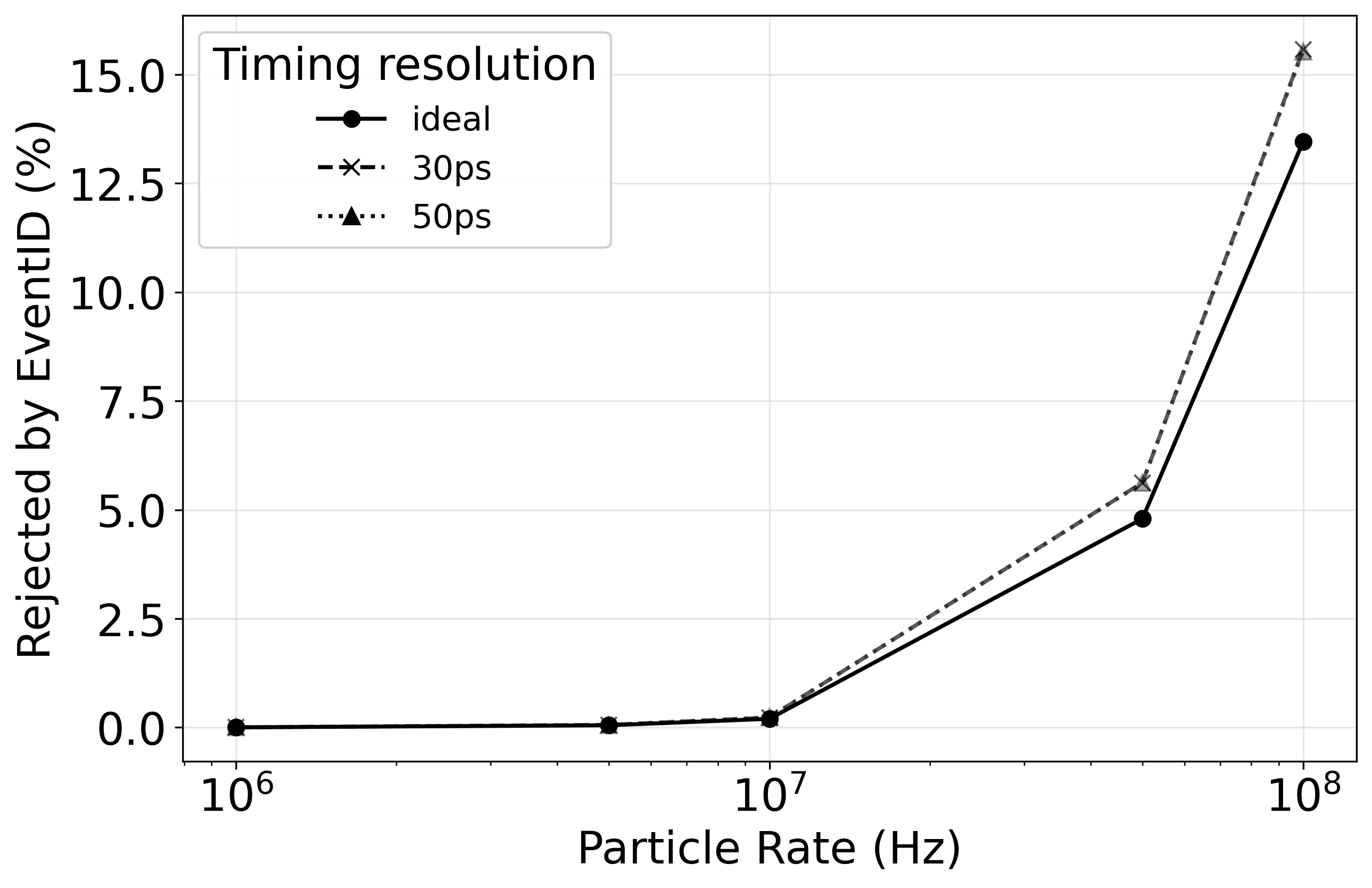}
        \caption{Mismatch due to different EventID.}
        \label{fig:Subfigure2.3}
    \end{minipage}  
\hfill
\setcounter{figure}{2}
\setcounter{subfigure}{3}
    \begin{minipage}[t]{0.48\textwidth}
        \includegraphics[width=\linewidth]{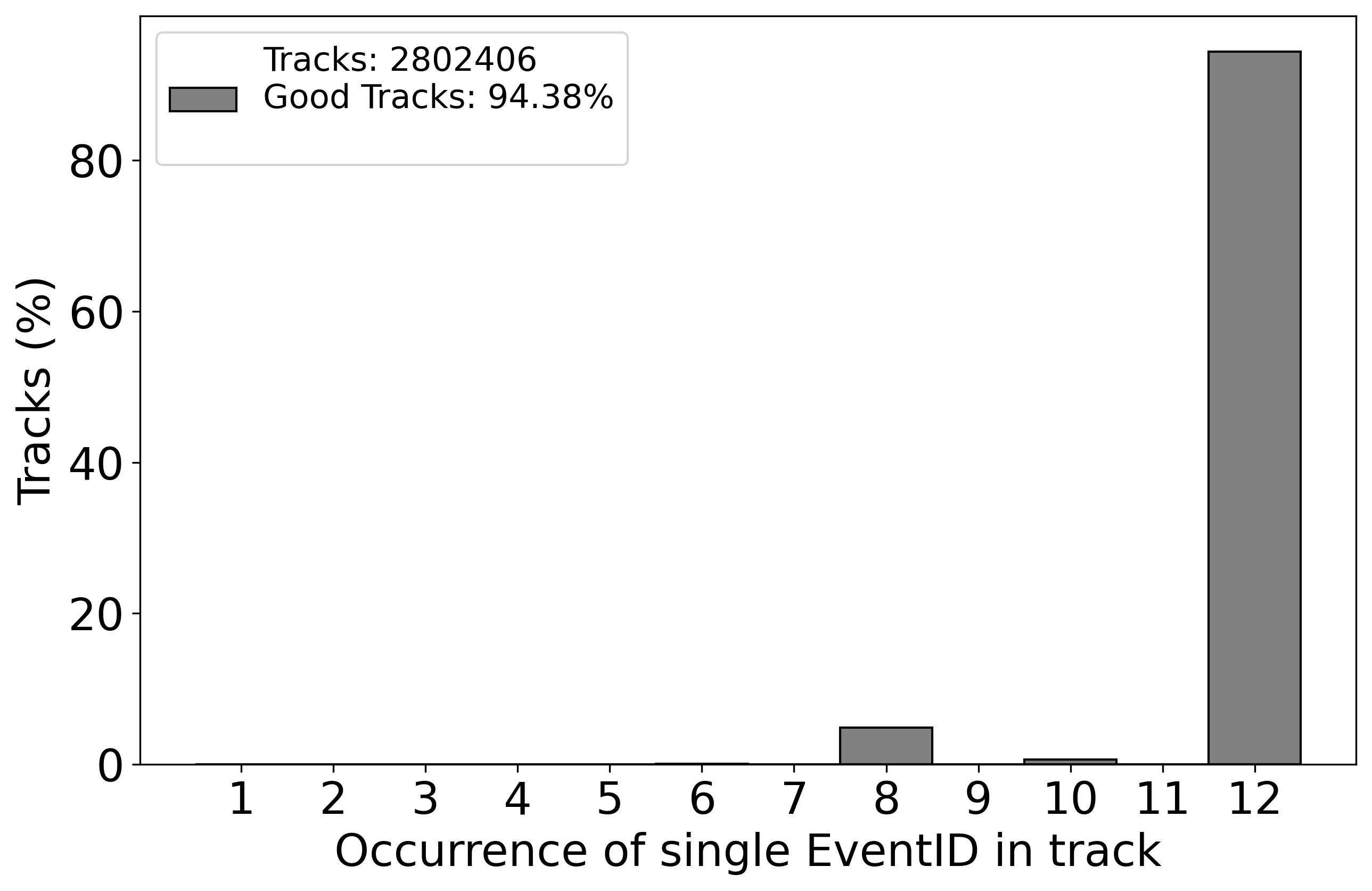}
        \caption{Same EventID within one track.}
        \label{fig:Subfigure2.4}
    \end{minipage}
\setcounter{figure}{2}
\setcounter{subfigure}{-1}
    \caption{Analysis of tracking performance using Corryvreckan with simulated He ions at \qty{124.4}{\mega\electronvolt} without phantom. \textbf{(A)} Evaluation of track purity (EventID and ParentID). \textbf{(B)} Mismatch due to different ParentID. \textbf{(C)} Mismatch due to different EventID. \textbf{(D)} Same EventID within one track for a particle rate of \qty{5e7}{\hertz} and a detector time resolution of \qty{50}{\pico\second}.}
    \label{fig:fig2}
\end{subfigure}

\setcounter{figure}{3}
\setcounter{subfigure}{0}
\begin{subfigure}[H]
\setcounter{figure}{3}
\setcounter{subfigure}{0}
    \centering
    \begin{minipage}[t]{0.48\textwidth}
        \includegraphics[width=\linewidth]{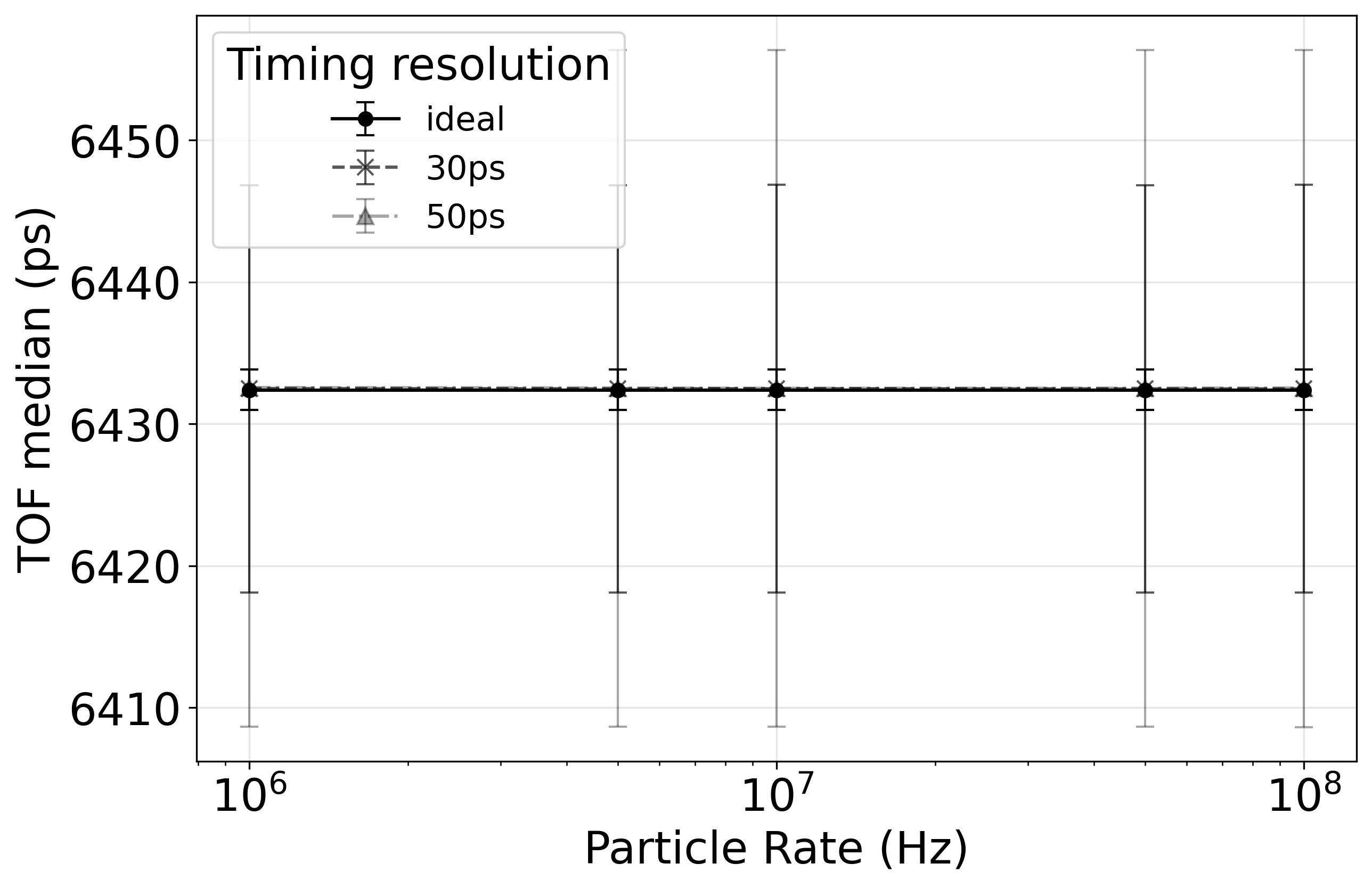}
        \caption{Measured TOF.}
        \label{fig:Subfigure3.1}
    \end{minipage}  
\hfill
\setcounter{figure}{3}
\setcounter{subfigure}{1}
    \begin{minipage}[t]{0.48\textwidth}
        \includegraphics[width=\linewidth]{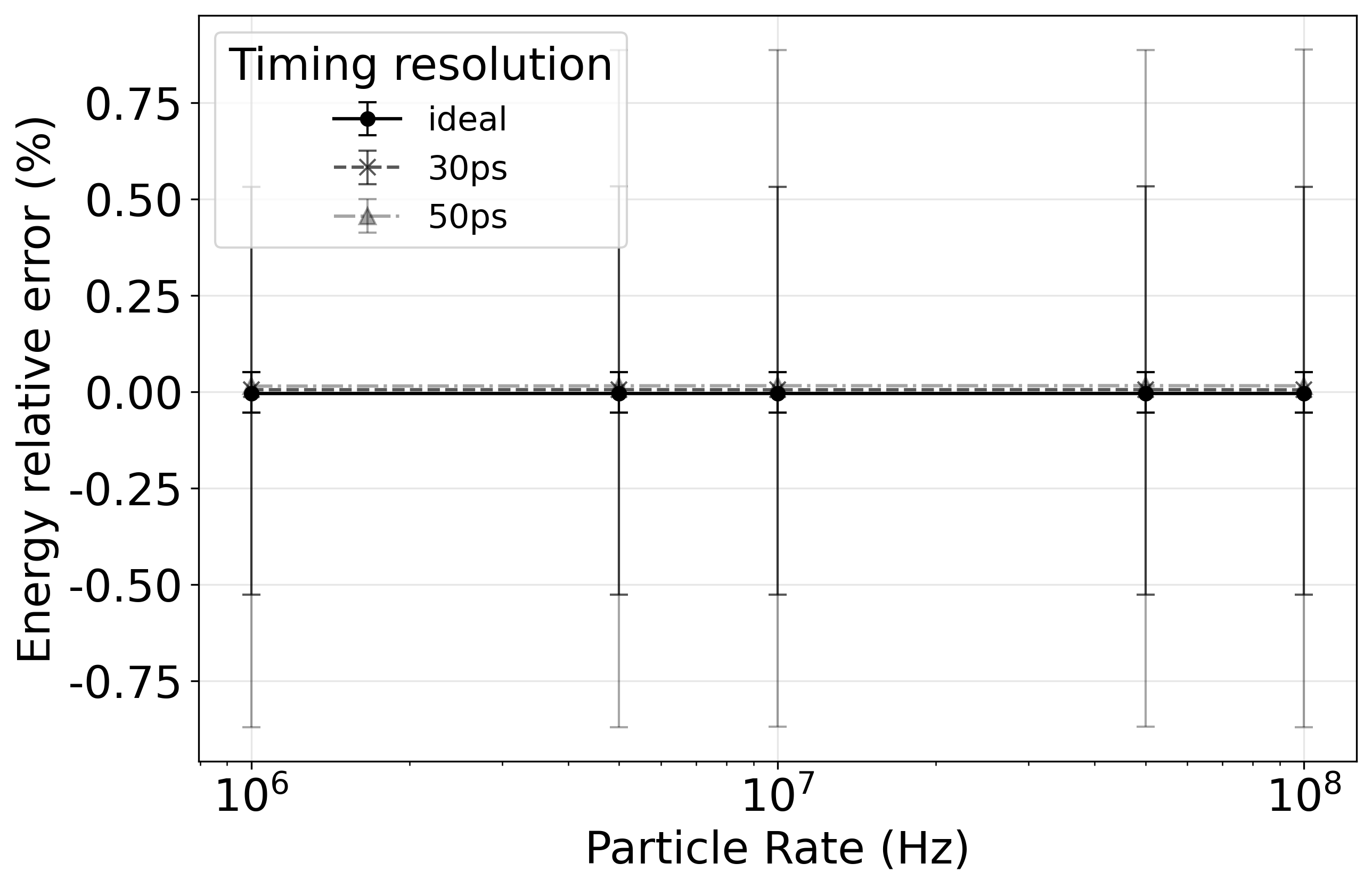}
        \caption{Relative error of reconstructed energy.}
        \label{fig:Subfigure3.2}
    \end{minipage}
\vspace{0.5cm}
\setcounter{figure}{3}
\setcounter{subfigure}{2}
    \centering
    \begin{minipage}[t]{0.48\textwidth}
        \includegraphics[width=\linewidth]{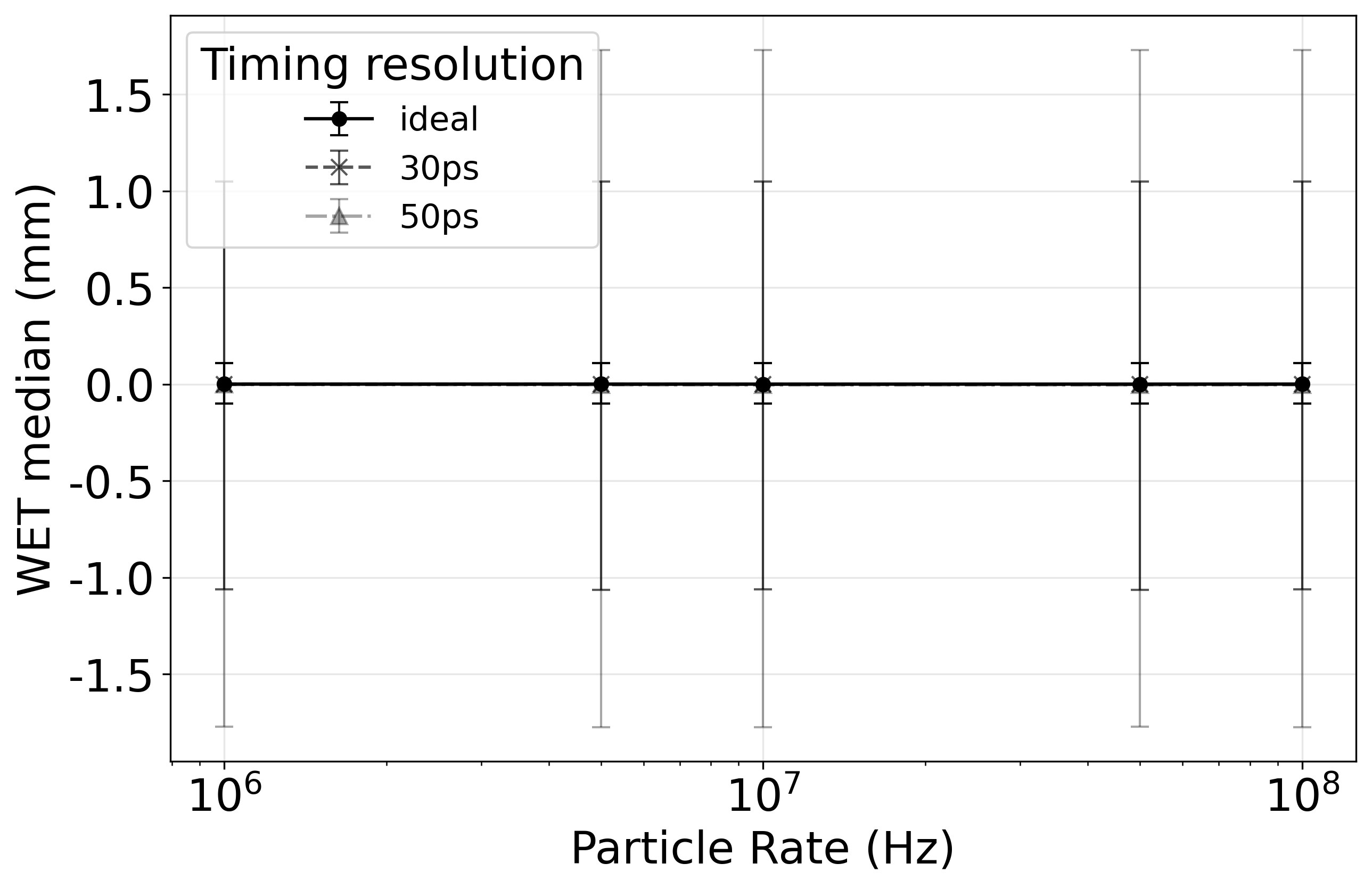}
        \caption{Absolute error of reconstructed WET.}
        \label{fig:Subfigure3.3}
    \end{minipage}  

\setcounter{figure}{3}
\setcounter{subfigure}{-1}
    \caption{Evaluation of precision and accuracy results for simulated He ions at \qty{124.4}{\mega\electronvolt} without phantom. Error bars refer to the quartiles $\text{Q}_1$ and $\text{Q}_2$. \textbf{(A)} Measured TOF. \textbf{(B)} Relative error of reconstructed energy with reference to simulated energy in front of detector 5. \textbf{(C)} Absolute error of reconstructed WET.}
    \label{fig:3}
\end{subfigure}

\setcounter{figure}{4}
\setcounter{subfigure}{0}
\begin{subfigure}[H]
\setcounter{figure}{4}
\setcounter{subfigure}{0}
    \centering
    \begin{minipage}[b]{0.48\textwidth}
        \includegraphics[width=\linewidth]{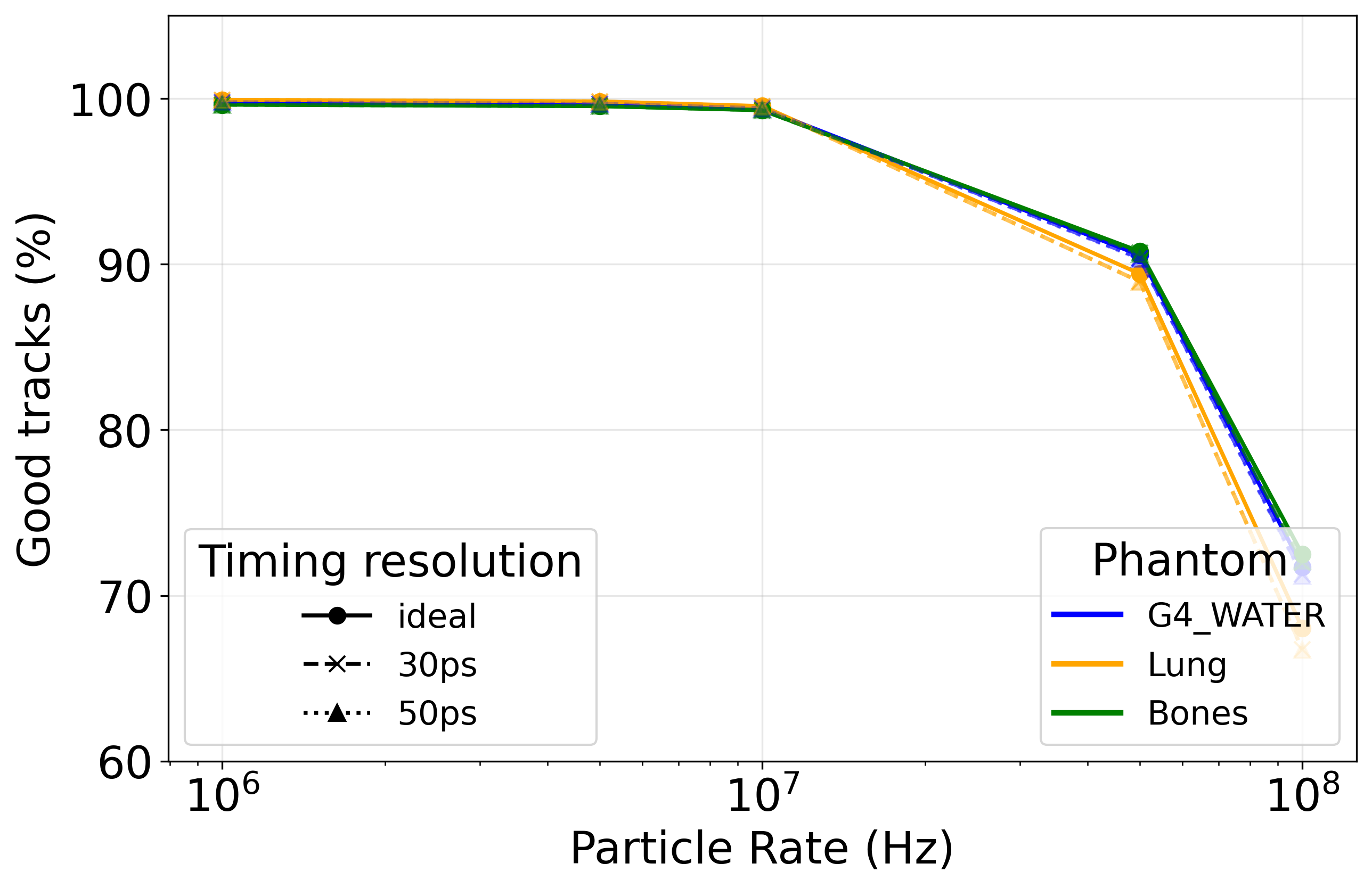}
        \caption{Track purity.}
        \label{fig:Subfigure4.1}
    \end{minipage}  
\hfill
\setcounter{figure}{4}
\setcounter{subfigure}{1}
    \begin{minipage}[b]{0.48\textwidth}
        \includegraphics[width=\linewidth]{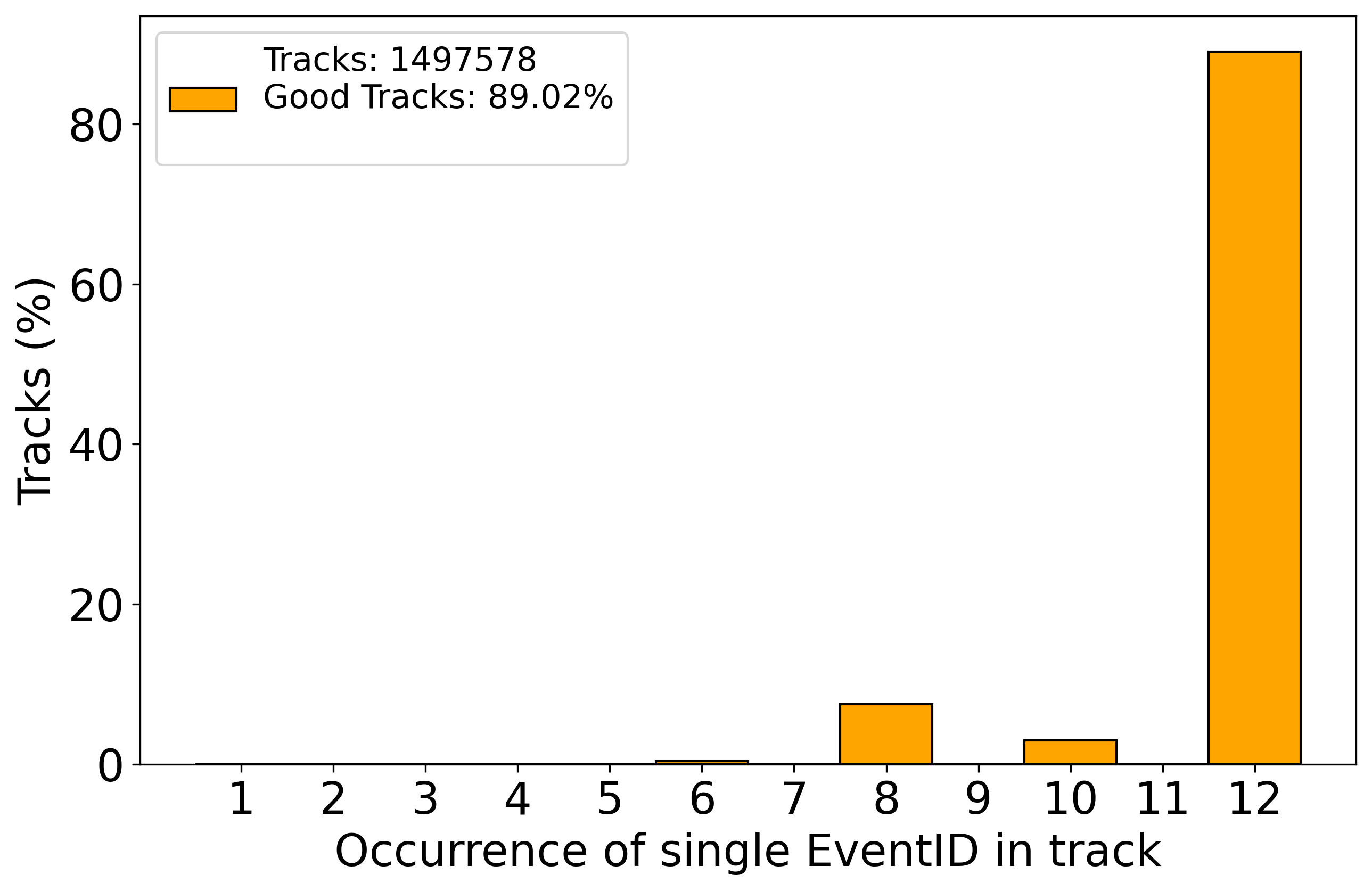}
        \caption{Same EventID within one track.}
        \label{fig:Subfigure4.2}
    \end{minipage}
\vspace{0.5cm}
\setcounter{figure}{4}
\setcounter{subfigure}{2}
    \centering
    \begin{minipage}[b]{0.48\textwidth}
        \includegraphics[width=\linewidth]{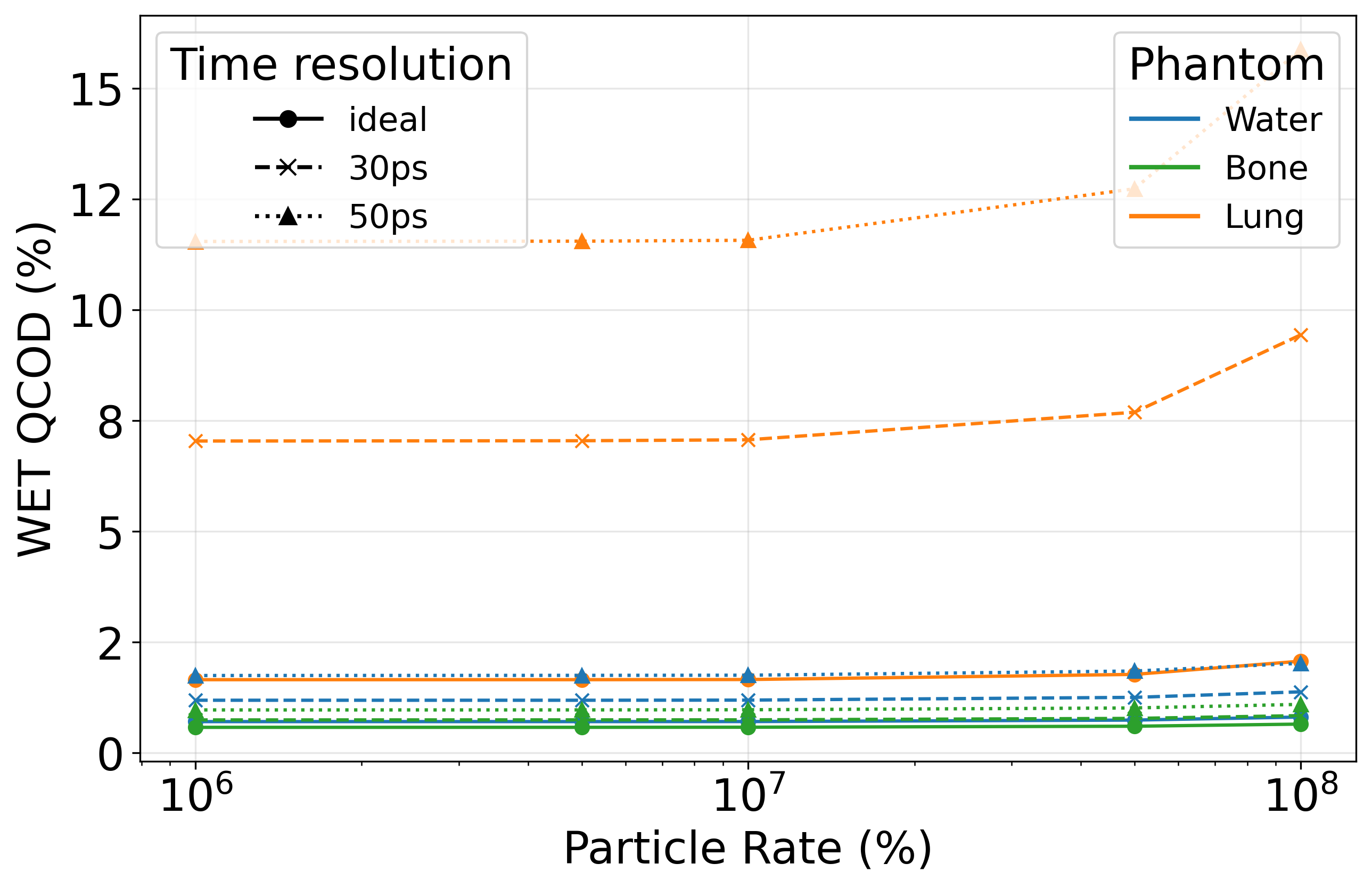}
        \caption{QCOD of WET distribution.}
        \label{fig:Subfigure4.3}
    \end{minipage}  
\hfill
\setcounter{figure}{4}
\setcounter{subfigure}{3}
    \begin{minipage}[b]{0.48\textwidth}
        \includegraphics[width=\linewidth]{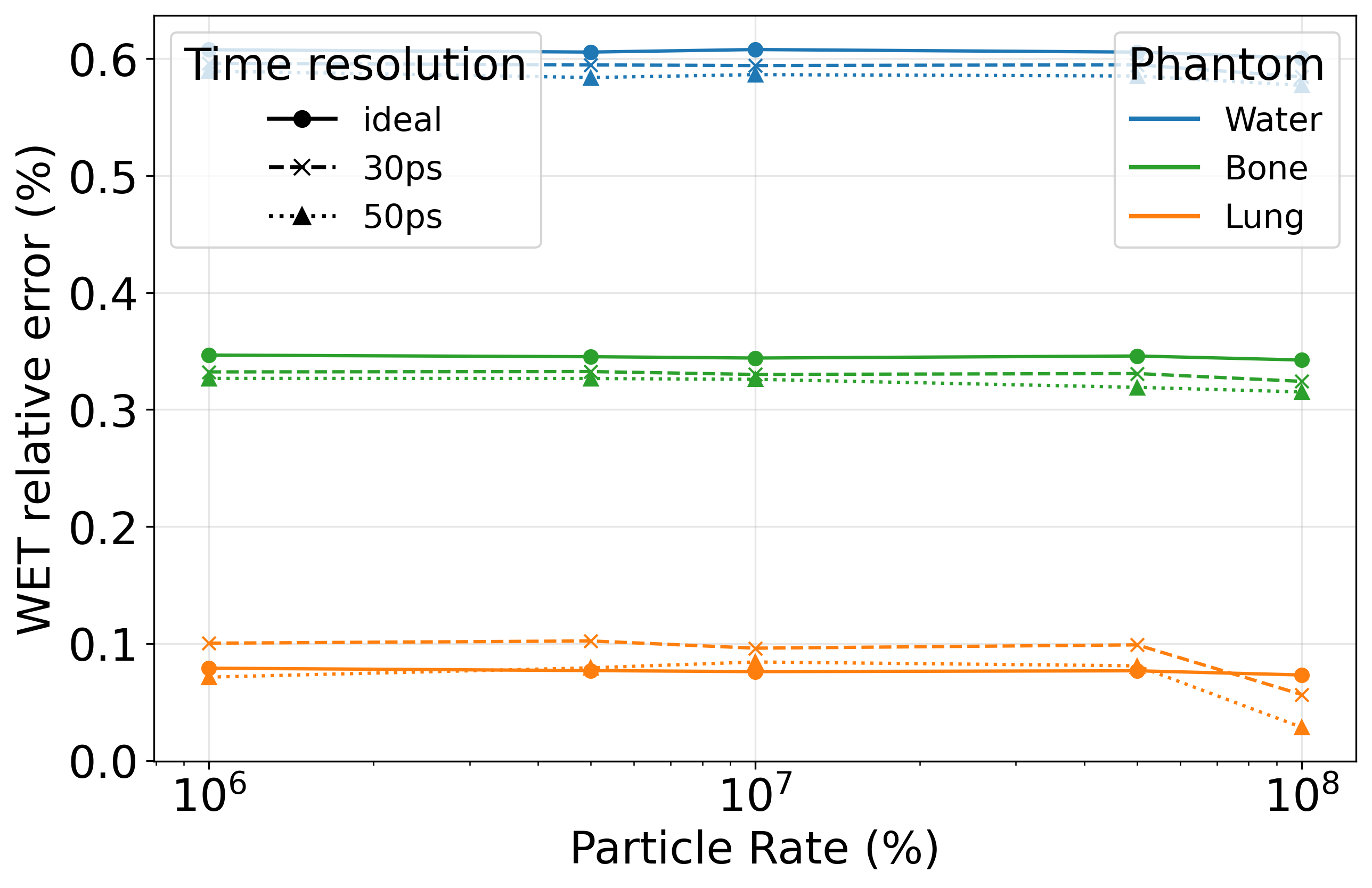}
        \caption{Relative WET error.}
        \label{fig:Subfigure4.4}
    \end{minipage}

\setcounter{figure}{3}
\setcounter{subfigure}{-1}
    \caption{Analysis of tracking and WET reconstruction performance for simulated He ions at \qty{124.4}{\mega\electronvolt} with \qty{5}{\centi\metre} thick phantoms of the materials \textit{G4\_WATER}, \textit{Lung} and \textit{Bones}. \textbf{(A)} Track purity (EventID and ParentID). \textbf{(B)} Same EventID within one track for a \textit{Lung} phantom with \qty{5}{\centi\metre} thickness at a particle rate of \qty{5e7}{\hertz} and a detector time resolution of \qty{50}{\pico\second}. \textbf{(C)} QCOD of WET distribution. \textbf{(D)} Relative error of mean of reconstructed WET with respect to simulated ground truth. The error bars are excluded for better visibility, for uncertainty estimation see (C).}
    \label{fig:4}
\end{subfigure}

\end{document}